\documentclass[a4paper,12pt]{article}

\usepackage{times}
\usepackage[utf8]{inputenc}
\usepackage[T1]{fontenc}
\usepackage{amsmath,amssymb,amsthm}
\usepackage{graphicx}
\usepackage{booktabs,subcaption}
\usepackage[round,authoryear]{natbib}
\usepackage[margin=2.5cm]{geometry}
\usepackage{hyperref}
\usepackage{xcolor}

\newcommand{\pmpgraphics}[2]{\IfFileExists{figures/#1.pdf}{\includegraphics[width=\textwidth]{#1}}{\includegraphics[width=\textwidth]{#2}\par{\scriptsize\color{red}interim figure}}}

\providecommand{\citev}{}
\renewcommand{\citev}{\cite}
\newcommand{\fig}{Figure~}

\newcommand{\speed}{V}
\newcommand{\heading}{\psi}
\newcommand{\altitude}{z}
\newcommand{\fpa}{\gamma}
\newcommand{\vrel}{\mathbf{w}}

\newtheorem{proposition}{Proposition}
\newtheorem{lemma}{Lemma}

\theoremstyle{remark}

\graphicspath{{figures/}{../figures/}}

\title{Airspace design with twisted layers:\\linking UAV speed and heading to altitude}
\author{Victor L. Knoop \and Serge P. Hoogendoorn}
\date{}

\begin{document}
\maketitle

\begin{abstract}
The number of unmanned aerial vehicles (UAVs, drones) in low-altitude urban airspace is expected to rise. With more vehicles, encounters become more frequent, which is a safety risk and requires conflict resolution. Structuring the airspace can reduce these conflicts. 
We propose the twisted-layer airspace, a rule that prescribes the velocity of a UAV as a function of its altitude only: the speed increases linearly with altitude, and the heading rotates linearly with altitude. UAVs at the same altitude therefore fly with the same velocity and do not interact. Each heading is available at a sequence of altitudes with increasing speed, comparable to local roads, arterials and freeways in a road network. Using a gas-kinetic conflict model, we show that the conflict rate between cruising UAVs is lower than in free flight. The reduction in conflict rate ranges from a factor of 3 to 30. We formulate the minimum-time trajectory of a single UAV in this twisted-layer airspace as an optimal control problem. Analytically, we show that the UAV climbs along a helix of fixed radius to a cruising altitude. The optimal cruise altitude increases with trip length. For longer trips, climbing to a higher layer has diminishing returns, so that for these longer trips several layers yield almost the same trip time. Numerical solutions with Pontryagin's minimum principle confirm these results. Longer trips endogenously spiral up more turns to faster layers. For short trips, the direction of the destination matters more than its distance. This paper introduces the concept and shows its benefits. In future work, the concept can be refined further with more realistic assumptions and multi-drone simulations. 
\end{abstract}


\section{Introduction}

Unmanned aerial vehicles (UAVs) are increasingly used for civil and commercial purposes. Delivery of parcels and meals is a prominent example, and demand estimates for a single European metropolitan area suggest hourly drone traffic volumes well beyond present-day commercial aviation \citev{doole2020estimation}. Such densities in the very-low-level airspace above cities raise the question of how the airspace should be organised so that it remains safe and efficient \citev{kopardekar2016utm, bauranov2021designing}.

Conventional air traffic control relies on a central controller who separates aircraft. For large numbers of small, automated vehicles, this is neither scalable nor desirable. The alternative, studied extensively for manned aviation under the name \emph{free flight}, delegates separation to the vehicles themselves \citev{hoekstra2002designing}. Each vehicle then detects and resolves conflicts with the vehicles around it \citev{kuchar2000review}. Communication and computation constraints make it impossible for a UAV to coordinate with every other UAV, so the number of interactions has to stay low for such a decentralised system to work.

An interaction, or \emph{conflict}, arises when two vehicles are predicted to come closer than a prescribed separation distance, i.e., when one is predicted to enter the protected zone of the other. Conflicts can be resolved by adapting the paths of the vehicles, but each resolution manoeuvre costs time and energy, and resolutions may trigger new conflicts. It is therefore preferable to design the airspace such that conflicts do not arise in the first place. This can be done in road-like tubes, e.g., \citev{Ru:2026}. This can also be done in layers. In such a \emph{layered} airspace design, in which the cruising altitude depends on the direction of flight \citev{sunil2015metropolis, sunil2017analysis}. Vehicles in the same layer then fly in similar directions, which reduces their relative velocities and hence the conflict rate.

This paper takes the layered approach one step further. We propose an airspace rule in which both the heading and the speed of a UAV follow from its altitude: the speed increases linearly with altitude and the heading rotates linearly with altitude. Contrary to some other approaches with layers and speed or heading ranges, in this novel approach, the coupling is strict. Moreover, the heading and speed change continuously, and there are no discrete layers. Under this rule, all UAVs at one altitude thus fly with exactly the same velocity vector and cannot conflict. UAVs at slightly different altitudes have only slightly different velocities, so conflicts between them are rare and slow. Because the heading wraps around every full turn, each heading is available at several altitudes, each at a higher speed. As on a road network, a UAV making a short trip uses a low, slow layer, while a UAV making a long trip climbs to a high, fast layer.

The contributions of this paper are as follows. First, we introduce the concept and give its governing equations. Second, we derive, using a gas-kinetic conflict model, a closed-form expression for the reduction of the conflict rate relative to unstructured airspace, and identify the twist rate $\beta$ as the main design parameter. Third, we formulate the minimum-time trajectory of a single UAV as an optimal control problem, solve it numerically, and explain the results with a closed-form approximation. Interactions between multiple UAVs and the resulting traffic patterns are the subject of a subsequent paper.

The remainder of this paper is organised as follows. Section~\ref{sec:literature} reviews the literature on airspace design and traffic flow for UAVs. Section~\ref{sec:concept} introduces the concept and proves its safety benefit. Section~\ref{sec:setup} describes the single-UAV trajectory optimisation and derives analytical properties of optimal paths. Section~\ref{sec:results} presents the numerical results, and Section~\ref{sec:conclusions} discusses the concept and concludes.

\section{Literature review}\label{sec:literature}
The relation between airspace structure and capacity was studied systematically in the Metropolis project \citev{sunil2015metropolis}. Four concepts with increasing levels of structure were compared in fast-time simulations at extreme traffic densities: full mix (unstructured free flight), layers, zones and tubes. The results showed that structure is beneficial only if it fits the traffic demand pattern. For uniformly distributed demand, a decentralised layered concept, in which every altitude band is reserved for a range of headings, gave the best balance between safety, efficiency and stability \citev{sunil2016influence, sunil2017analysis}. Its benefit stems from the reduced relative velocities between aircraft cruising at the same altitude, while it still allows direct horizontal routes. Heading-dependent cruising levels are not new: the semicircular rule for manned aviation also assigns cruising levels by direction of flight \citev{icao2005annex2}. The layered concept refines this rule to many layers.

The safety of an airspace design can be quantified analytically with so-called gas models, which treat aircraft as molecules moving in straight lines and count their encounters \citev{endoh1982aircraft, jardin2005analytical}. In such models, the conflict rate scales with the square of the traffic density and with the mean relative speed between aircraft. \citet{sunil2018conflict} derived three-dimensional conflict count models of this type for unstructured and layered airspace and validated them against simulations. We use the same type of model in Section~\ref{sec:safety}.

Urban drone traffic may be confined to the airspace above the street network. \citet{doole2021constrained} applied road-based analogies, such as one-way and two-way streets combined with height layers, to such constrained urban airspace, and \citet{doole2022merge} studied merging at intersections. \citet{badea2021limitations} discussed the limitations of conflict prevention and resolution in this setting, and Metropolis~II compared centralised separation management with decentralised management in high-density urban airspace \citev{veytia2022metropolis2}. \citet{aarts2023capacity} derived an analytical model for the capacity of constrained urban airspace. They showed that the entire airspace can become unstable once a single intersection reaches its capacity.

From the traffic flow perspective, \citet{cummings2021emergence} found a four-dimensional fundamental diagram in simulated urban air mobility traffic. Likewise, \citet{haddad2021traffic} called this a macroscopic fundamental diagram (MFD) for low-altitude air city transport, in which the airspace is divided into regions and vertical layers, and used it for feedback flow control. \citet{safadi2023mfd} constructed MFDs from microscopic simulations of drone interactions, and \citet{safadi2024integrated} combined departure management and boundary control. These studies show that congestion in air traffic is closely related to the number of interactions between vehicles.

Existing layered designs link heading to altitude in discrete steps, and all UAVs within a layer may still have different headings and speeds. To the best of our knowledge, no airspace design prescribes both heading and speed as continuous functions of altitude, so that vehicles at the same altitude have identical velocities. This paper proposes such a design and studies its consequences for safety and for the trajectories of individual UAVs.

\section{Twisted-layer airspace}\label{sec:concept}
Let $\altitude \geq 0$ denote the altitude of a UAV above ground level. The twisted-layer airspace prescribes the airspeed $\speed$ and the heading $\heading$ (measured counter-clockwise from the $x$-axis in the horizontal plane) as
\begin{align}
  \speed(\altitude) &= \alpha\,\altitude, \label{eq:speed}\\
  \heading(\altitude) &= \beta\,\altitude \pmod{2\pi}, \label{eq:heading}
\end{align}
with a speed gain $\alpha$ and a heading gain, or \emph{twist rate}, $\beta$. In the numerical examples of this paper $\alpha = 0.1$~kn/ft and $\beta = 1^\circ$/ft, i.e., a UAV at 360~ft flies at 36~kn heading east ($0^\circ$), and a UAV at 450~ft flies at 45~kn heading north ($90^\circ$).

Equation~\eqref{eq:heading} implies that a given heading $\chi \in [0,2\pi)$ is available at the discrete set of altitudes
\begin{equation}\label{eq:layers}
  \mathcal{Z}(\chi) = \left\{ \frac{\chi + 2\pi k}{\beta} \;:\; k = 0,1,2,\dots \right\},
\end{equation}
which are spaced $\Delta = 2\pi/\beta$ apart (360~ft in the examples). By Equation~\eqref{eq:speed}, each next altitude for the same heading is faster by $\alpha\Delta$ (36~kn). The airspace thus offers a hierarchy of parallel ``roads'' for every direction, similar to local roads, arterials and freeways.

The rule is decentralised: a UAV needs to know only its own altitude to determine the required speed and heading. No communication is required to follow the rule; the conflicts that remain (Section~\ref{sec:safety}) are resolved by the UAVs, as in free flight.

This design is a continuous variant of the layered approach. The layered concept of Metropolis assigns a range of headings to discrete altitude bands \citev{sunil2015metropolis}. The twisted-layer airspace is the limit of infinitely many infinitely thin layers, with speed as an additional organising variable.

The design means that there are no interactions within an altitude. All UAVs at exactly the same altitude have the same velocity vector. Their relative positions are fixed, so they can never come into conflict with each other. Each altitude carries a homogeneous stream of traffic.
Risk is concentrated in altitude changes, and in paths that differ slightly in altitude. The former are more likely, since UAVs are expected to climb and descend to reach their layer. These might be concentrated near the origins and destinations, and are hence mainly a local concern. Interactions between UAVs with a slightly different heading are unlikely, since their relative speed is almost zero (slightly different altitude means slightly different heading and slightly different speed); these can hence be easily foreseen and manually handled. The question is therefore how often UAVs at nearby altitudes come into conflict. This is answered next.

\section{Properties of conflict rates}\label{sec:properties}

This section quantifies how often UAVs come into conflict in the twisted-layer airspace, compared with unstructured airspace, i.e., free flight. Two UAVs can only come into conflict if they move relative to each other; UAVs with the same velocity keep their mutual distance. The number of conflicts is therefore governed by the relative speed between neighbouring UAVs. In free flight, neighbouring UAVs fly in arbitrary directions, so their relative speed is of the order of their speed. In the twisted-layer airspace, UAVs that are close in altitude fly in nearly the same direction at nearly the same speed, so their relative speed is small.

We quantify this reasoning in two steps. Section~\ref{sec:safety} derives the conflict rate as a function of the relative speed between UAVs, for both designs. Section~\ref{sec:relspeed} computes the relative speeds in each design and the resulting reduction of the conflict rate.

\subsection{Conflict rate in a gas-kinetic model}\label{sec:safety}
We compute the conflict rate, i.e., how often UAVs come within each other's protected zone. This rate reflects the intrinsic safety of the airspace design, independent of a particular conflict resolution algorithm. The derivation follows the gas-kinetic models of \citev{endoh1982aircraft, jardin2005analytical, sunil2018conflict}. We make the following assumptions: (i) UAVs fly level and in straight lines at constant velocity, without conflict resolution. (ii) In the altitude range of interest, the traffic density $\rho$ (UAVs per unit volume) is uniform. (iii) The protected zone is a cylinder with horizontal radius $S_h$ and vertical half-height $H$: two UAVs are in conflict if their horizontal distance is smaller than $S_h$ and their altitude difference $|\Delta\altitude|$ is smaller than $H$. (iv) In free flight, headings are independent and uniformly distributed on $[0,2\pi)$.

We derive the conflict rate in three steps. First, consider a UAV, A, at altitude $\altitude_1$, and the UAVs in a thin horizontal slab at altitude $\altitude_1 + u$ with thickness $du$. This slab contains $\rho\,du$ UAVs per unit horizontal area. Since all UAVs fly level, the altitude difference $u$ between UAV A and the slab is constant. The vertical conflict condition $|u| < H$ is therefore either always or never satisfied, and a conflict between UAV A and a UAV in the slab can only start through horizontal motion.

Second, consider the UAVs in the slab that move with a given horizontal velocity $\vrel$ relative to UAV A; in the twisted-layer airspace, these are all UAVs in the slab; in free flight, the UAVs with a given heading. A conflict starts when one of these UAVs enters the protected circle of radius $S_h$ around UAV A. Relative to these UAVs, the protected circle of UAV A moves at speed $|\vrel|$ and sweeps an area $2S_h|\vrel|\,dt$ in a time interval $dt$. Multiplying this swept area by the number of UAVs per unit area in the slab, $\rho\,du$, and taking the expectation $\mathbb{E}$ over the headings of the UAVs, gives the number of conflicts between UAV A and the slab that start in the time interval $dt$: $2S_h\,\mathbb{E}|\vrel|\,\rho\,du\,dt$. The height of the protected zone enters only in the next step.

Third, summing these numbers of new conflicts over all slabs within the vertical range of the protected zone, $-H < u < H$, and dividing by $dt$, gives the conflict rate of UAV A, i.e., the number of conflicts that UAV A starts per unit time:
\begin{equation}\label{eq:crate}
  c(\altitude_1) = 2 S_h\, \rho \int_{-H}^{H} \mathbb{E}\,|\vrel(\altitude_1,\altitude_1+u)|\;du .
\end{equation}
In free flight, the headings are random, so the relative speed $|\vrel|$ is a random variable. In the twisted-layer airspace, $\vrel$ is a deterministic function of the two altitudes, and the expectation $\mathbb{E}$ can be dropped. The integral over $u$ is needed because, in the twisted-layer airspace, the relative speed varies with the altitude difference $u$. If the relative speed were the same for all $u$, the conflict rate $c$ would reduce to $\rho\cdot 2S_h\cdot 2H\cdot|\vrel|$, i.e., the density times the volume swept by the protected zone per unit time.

The conflict rate $c$ applies to a single UAV. To obtain the conflict rate per unit volume, $C$, we multiply the conflict rate per UAV by the number of UAVs per unit volume and divide the result by two, because every conflict involves two UAVs and is thus counted twice:
\begin{equation}\label{eq:Cc}
  C = \tfrac12\,\rho\,c .
\end{equation}
Substituting Equation~\eqref{eq:crate} and writing the integral as $2H$ times the mean relative speed within the vertical protection range gives
\begin{equation}\label{eq:gas}
  C = \tfrac12\,\rho^2\,(4S_hH)\left(\frac{1}{2H}\int_{-H}^{H}\mathbb{E}\,|\vrel(\altitude,\altitude+u)|\,du\right)
    = \tfrac12\,\rho^2\,\sigma\,\langle|\vrel|\rangle ,
\end{equation}
with $\sigma = 4S_hH$ and $\langle|\vrel|\rangle = \frac{1}{2H}\int_{-H}^{H}\mathbb{E}\,|\vrel(\altitude,\altitude+u)|\,du$.
Equation~\eqref{eq:gas} is the standard form of a gas model. The conflict rate per unit volume, $C$, is quadratic in the density $\rho$, because both the number of UAVs per unit volume and the number of potential conflict partners per UAV are proportional to $\rho$. The conflict rate $C$ is further proportional to the cross-section $\sigma$ of the protected zone and to the mean relative speed $\langle|\vrel|\rangle$: the faster the neighbouring UAVs move relative to a UAV, the more of them pass through its protected zone per unit time. Only the mean relative speed depends on the airspace design, so for equal densities and protected zones, comparing the conflict rates of two designs thus amounts to comparing their mean relative speeds. Equivalently, for a given acceptable conflict rate $C$, the attainable density $\rho$ scales with $\langle|\vrel|\rangle^{-1/2}$.

\subsection{Relative speeds in free flight and in the twisted-layer airspace}\label{sec:relspeed}
Conflict rates hence depend on the density and the mean relative speed. We now compute the mean relative speed in free flight and in the twisted-layer airspace, and compare the resulting conflict rates.

For a fair comparison, we assume that in free flight, all UAVs at a certain altitude fly at the same speed $\speed$ as in the twisted-layer airspace. Two UAVs with a heading difference $\phi$ then have a relative speed $|\vrel| = 2\speed|\sin(\phi/2)|$. By assumption~(iv), $\phi$ is uniformly distributed, so the expected relative speed is
\begin{equation}\label{eq:wff}
  \langle|\vrel|\rangle_{\mathrm{FF}} = \frac{1}{2\pi}\int_0^{2\pi} 2\speed\left|\sin\frac{\phi}{2}\right| d\phi = \frac{4\speed}{\pi} \approx 1.27\,\speed .
\end{equation}

In the twisted-layer airspace, following Equations~\eqref{eq:speed}--\eqref{eq:heading}, the velocity vector $\mathbf{v}$ at altitude $\altitude$ is:
\begin{equation}\label{eq:vfield}
  \mathbf{v}(\altitude) = \alpha\altitude\,(\cos\beta\altitude, \sin\beta\altitude).
\end{equation}
The relative velocity of two UAVs at altitudes $\altitude$ and $\altitude+u$ is $\vrel = \mathbf{v}(\altitude+u) - \mathbf{v}(\altitude)$. 

\begin{lemma}[Relative speed]\label{lem:wexact}
In the twisted-layer airspace, the relative speed of two UAVs at altitudes $\altitude$ and $\altitude+u$, with speeds $\speed_1 = \alpha\altitude$ and $\speed_2 = \alpha(\altitude+u)$, is given by
\begin{equation}\label{eq:wexact}
  |\vrel(\altitude,\altitude+u)|^2 = \speed_1^2 + \speed_2^2 - 2\speed_1\speed_2\cos(\beta u)
  = \alpha^2u^2 + 4\speed_1\speed_2\sin^2\!\left(\frac{\beta u}{2}\right).
\end{equation}
\end{lemma}
\begin{proof}
The first equality is the law of cosines: with $\vrel = \mathbf{v}_2 - \mathbf{v}_1$, we have $|\vrel|^2 = |\mathbf{v}_1|^2 + |\mathbf{v}_2|^2 - 2\,\mathbf{v}_1\cdot\mathbf{v}_2$, and $\mathbf{v}_1\cdot\mathbf{v}_2 = \speed_1\speed_2\cos(\heading_2-\heading_1)$ with $\heading_2 - \heading_1 = \beta u$ by Equation~\eqref{eq:heading}. The second equality follows by adding and subtracting $2\speed_1\speed_2$, and using $\speed_2-\speed_1 = \alpha u$ and $1-\cos x = 2\sin^2(x/2)$:
\begin{align*}
  \speed_1^2 + \speed_2^2 - 2\speed_1\speed_2\cos(\beta u)
  &= \left(\speed_2 - \speed_1\right)^2 + 2\speed_1\speed_2\left(1-\cos(\beta u)\right)\\
  &= \alpha^2u^2 + 4\speed_1\speed_2\sin^2\!\left(\frac{\beta u}{2}\right). \qedhere
\end{align*}
\end{proof}

The first term of Equation~\eqref{eq:wexact}, $\alpha^2u^2$, is due to the speed difference between the two UAVs, and the second term is due to their heading difference. For small altitude differences, the relative speed $|\vrel|$ is approximately proportional to $u$. The proportionality constant is the rate at which the velocity vector $\mathbf{v}$ changes with altitude, $|d\mathbf{v}/d\altitude|$. Note that if this proportionality constant were zero, all UAVs would fly with the same velocity and no conflicts would arise. This would also imply that UAVs have no freedom to choose their path and hence never reach their destination. For altitude differences that are small compared with the altitude and with a full rotation of the heading, the relative velocity simplifies as follows.
\begin{lemma}[Relative speed for small altitude differences]\label{lem:wlin}
For $|u| \ll \altitude$ and $\beta|u| \ll 1$, the relative speed of two UAVs at altitudes $\altitude$ and $\altitude+u$ in twisted-layer airspace can be expressed as a first-order Taylor expansion as:
\begin{equation}\label{eq:wlin}
  |\vrel(\altitude,\altitude+u)| =
   \left|\frac{d\mathbf{v}}{d\altitude}\right| |u| + O(u^2) =
    \alpha\sqrt{1+\beta^2\altitude^2}\;|u| + O(u^2).
\end{equation}
\end{lemma}
\begin{proof}
Differentiating Equation~\eqref{eq:vfield} gives
\begin{equation*}
  \frac{d\mathbf{v}}{d\altitude} = \alpha\,(\cos\beta\altitude, \sin\beta\altitude) + \alpha\beta\altitude\,(-\sin\beta\altitude, \cos\beta\altitude).
\end{equation*}
The first vector points in the direction of flight, and the second vector is perpendicular to the direction of flight. Hence, $|d\mathbf{v}/d\altitude|^2 = \alpha^2 + \alpha^2\beta^2\altitude^2 = \alpha^2(1+\beta^2\altitude^2)$, and $|d\mathbf{v}/d\altitude| = \alpha\sqrt{1+\beta^2\altitude^2}$. 
\end{proof}

Within the protected zone, the altitude difference ranges up to $|u| = H$, so Lemma~\ref{lem:wlin} describes the entire protected zone only if $H \ll \altitude$, i.e., the speed changes little within $H$, and $\beta H \ll 1$, i.e., the heading changes little within $H$. The second condition depends on the design: a twist rate for which the heading rotates by a substantial angle over the height of the protected zone violates it.

The other extreme is a design in which the heading changes so quickly that all directions occur within one vertical separation distance $H$ above and below a UAV, i.e., in which the heading makes a full turn over the height $2H$ of the protected zone ($\beta H = \pi$). In that case, all flight directions are present within the protected zone, and there is no gain compared with free flight. In the remainder of this paper, we therefore assume that the heading makes less than a full turn within the protected zone, $\beta H < \pi$. 

The ratio of the mean relative speeds (free flight compared to twisted-layer) also equals the ratio of the conflict rates. $R = C_{\mathrm{FF}}/C_{\mathrm{TL}} = \langle|\vrel|\rangle_{\mathrm{FF}}/\langle|\vrel|\rangle_{\mathrm{TL}}$ is therefore the factor by which the twisted-layer airspace reduces the conflict rate. 

We define three dimensionless variables: $\theta = \beta H$ is the rotation of the heading over the vertical half-height of the protected zone, $\varepsilon = H/\altitude = \alpha H/\speed$ is the relative change of the speed over that half-height, and $s = u/H$ is the altitude difference in units of the half-height of the protected zone.

\begin{proposition}[Conflict-rate reduction]\label{prop:reduction}
Under assumptions (i)--(iv), comparing at the same local speed $\speed = \alpha\altitude$, and for $\altitude \geq H$, the ratio of the conflict rate in free flight to that in the twisted-layer airspace is
\begin{equation}\label{eq:Rgen}
  R(\theta,\varepsilon) = \frac{C_{\mathrm{FF}}}{C_{\mathrm{TL}}}
  = \frac{4/\pi}{\displaystyle \frac12\int_{-1}^{1}\sqrt{\varepsilon^2 s^2 + 4\,(1+\varepsilon s)\sin^2\!\left(\frac{\theta s}{2}\right)}\;ds} .
\end{equation}
\end{proposition}
\begin{proof}
Substituting $u = Hs$ in Lemma~\ref{lem:wexact}, with $\speed_1 = \speed$, $\speed_2 = \speed(1+\varepsilon s)$ and $\alpha u = \speed\varepsilon s$, gives the relative speed
\begin{equation*}
  |\vrel| = \speed\sqrt{\varepsilon^2s^2 + 4(1+\varepsilon s)\sin^2(\theta s/2)} .
\end{equation*}
In the twisted-layer airspace, $\vrel$ is deterministic, so the mean relative speed in Equation~\eqref{eq:gas} is the average of $|\vrel|$ over the altitude differences $u$ within the protected zone. Changing the integration variable from $u$ to $s = u/H$, with $du = H\,ds$, gives
\begin{equation*}
  \langle|\vrel|\rangle_{\mathrm{TL}} = \frac{1}{2H}\int_{-H}^{H}|\vrel|\,du = \frac{1}{2H}\int_{-1}^{1}|\vrel|\,H\,ds
  = \speed\cdot\frac12\int_{-1}^{1}\sqrt{\varepsilon^2s^2 + 4(1+\varepsilon s)\sin^2(\theta s/2)}\;ds ,
\end{equation*}
i.e., the speed $\speed$ times the denominator of Equation~\eqref{eq:Rgen}. 
Substituting Equation~\eqref{eq:wff} and the expression above in the ratio $R(\theta,\varepsilon) = C_{\mathrm{FF}}/C_{\mathrm{TL}} = \langle|\vrel|\rangle_{\mathrm{FF}}/\langle|\vrel|\rangle_{\mathrm{TL}}$, the speed $\speed$ cancels, and we obtain Equation~\eqref{eq:Rgen}. The condition $\altitude \geq H$ ensures $1+\varepsilon s \geq 0$, i.e., the protected zone lies above the ground.
\end{proof}

\begin{figure}[tb]
  \centering
  \includegraphics[width=0.65\textwidth]{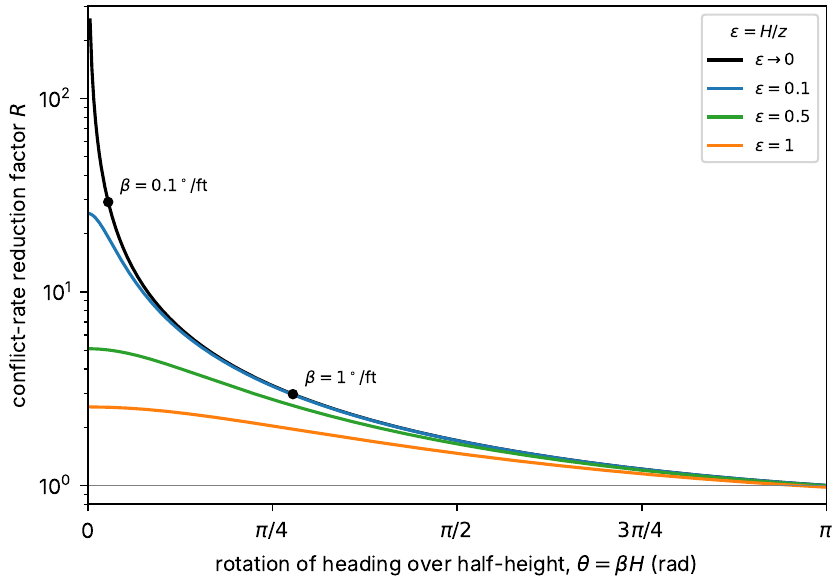}
  \caption{Conflict-rate reduction factor $R$ of the twisted-layer airspace relative to free flight (Proposition~\ref{prop:reduction}, Equation~\eqref{eq:Rgen}, numerical integration), as a function of the rotation of the heading over the half-height of the protected zone, $\theta = \beta H$, for several values of the relative speed change $\varepsilon = H/\altitude$. Markers: $H = 50$~ft with $\beta = 0.1^\circ$/ft and $\beta = 1^\circ$/ft, at cruising altitudes ($\varepsilon \to 0$).}
  \label{fig:reductionv2}
\end{figure}

Figure~\ref{fig:reductionv2} shows the reduction factor of Proposition~\ref{prop:reduction}, computed by numerical integration, within the design range $0 < \theta \leq \pi$. The reduction factor decreases with the rotation $\theta$ and equals one for $\theta = \pi$, where all flight directions occur within the protected zone. It also decreases with $\varepsilon$, because the speed difference between altitudes adds to the relative speed; this effect is relevant close to the ground, where $\varepsilon$ is large, and small at cruising altitudes. With $\beta = 1^\circ$/ft and $H = 50$~ft ($\theta = 0.87$~rad), the conflict rate at cruising altitudes is reduced by a factor of $R = 3.0$; with $\beta = 0.1^\circ$/ft ($\theta = 0.087$~rad), by a factor of $29$.

\begin{figure}
  \centering
  \begin{subfigure}{0.49\textwidth}
    \centering
    \includegraphics[width=\textwidth]{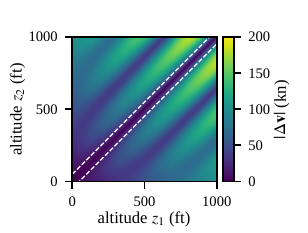}
    \caption{Twisted layer, $\beta = 1^\circ$/ft}\label{fig:heatmap_tl}
  \end{subfigure}\hfill
  \begin{subfigure}{0.49\textwidth}
    \centering
    \includegraphics[width=\textwidth]{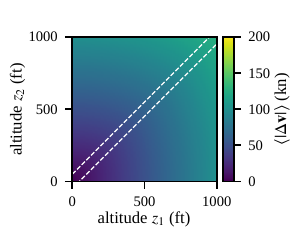}
    \caption{Free flight}\label{fig:heatmap_ff}
  \end{subfigure}\hfill
  \begin{subfigure}{0.49\textwidth}
    \centering
    \includegraphics[width=\textwidth]{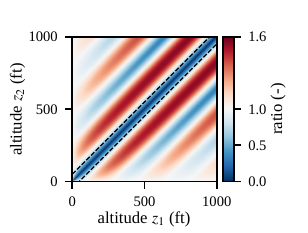}
    \caption{Ratio of (a) to (b)}\label{fig:heatmap_ratio}
  \end{subfigure}
  \caption{Relative speeds between two cruising UAVs at altitudes $\altitude_1$ and $\altitude_2$, for $\alpha = 0.1$~kn/ft. (a) Relative speed in the twisted-layer airspace with $\beta = 1^\circ$/ft ($\beta H = 0.87$ for $H = 50$~ft), computed with the exact relative speed of Lemma~\ref{lem:wexact}. (b) Mean relative speed in free flight with the same altitude-dependent speeds but random headings. (c) Ratio of (a) to (b), i.e., the relative conflict rate of the twisted-layer airspace compared with free flight; blue: fewer conflicts than in free flight, red: more conflicts. Dashed lines: the band $|\altitude_1-\altitude_2| < H = 50$~ft in which conflicts can occur.}
  \label{fig:heatmap}
\end{figure}

Figure~\ref{fig:heatmap} shows the mean relative speed as a function of the altitudes of both UAVs. In the twisted-layer airspace (Figure~\ref{fig:heatmap_tl}), the relative speed vanishes along the diagonal $\altitude_1 = \altitude_2$, and increases gradually with the altitude difference within the band $|\altitude_1 - \altitude_2| < H$ in which conflicts can occur. 
In free flight (Figure~\ref{fig:heatmap_ff}), the mean relative speed does not depend on the altitude difference: it is as high within the band as outside the band, and much higher than in the twisted-layer airspace. Note that, in free flight, the relative speeds are also lower at lower altitudes, since, for a fair comparison, the speeds are assumed to be equal to those in the twisted-layer airspace and hence increase with altitude.

Figure~\ref{fig:heatmap_ratio} shows the ratio of Figures~\ref{fig:heatmap_tl} and~\ref{fig:heatmap_ff}, i.e., the relative speed in the twisted-layer airspace divided by the mean relative speed in free flight. Since the conflict rate between two UAVs is proportional to their relative speed, this ratio is the relative conflict rate of the twisted-layer airspace compared with free flight, for each pair of altitudes. Within the band $|\altitude_1 - \altitude_2| < H$, the ratio is well below one, and on average about $0.33$, i.e., the inverse of the reduction factor $R \approx 3.0$, meaning a factor 3 fewer conflicts. The values outside the band can indeed be above 1, but do not matter since UAVs can pass each other at different altitudes.

The analysis above assumed that the UAVs fly level. However, there might be interactions when changing altitude. 
A UAV climbing at flight-path angle $\fpa$ has horizontal speed $\speed\cos\fpa$ and vertical speed $\speed\sin\fpa$. The velocity of the climbing UAV relative to a cruising UAV at the same altitude, in the plane spanned by the direction of flight and the vertical, is thus $\speed\,(\cos\fpa - 1, \sin\fpa)$, with magnitude
\begin{equation}
  |\vrel| = 2\speed\sin(\fpa/2).
\end{equation}
For $\fpa = 30^\circ$, this relative speed is $0.52\speed$, less than half the mean relative speed in free flight, $4\speed/\pi$. Climbing traffic thus also benefits from the rule. A full analysis of the conflicts of climbing and descending traffic, which also depends on the number of layers crossed, is left for future work.

\section{Resulting trajectories}\label{sec:setup}

To show how the rule works out for individual trips, we compute the fastest path of a single UAV between two points on the ground. This section describes the model, the numerical method and an analytical approximation of the solution.

At ground level, the rule~\eqref{eq:speed} prescribes zero speed, so a wing-based UAV could never take off. In the model and numerics, we therefore impose a minimum speed $\speed_{\min}$ near the ground:
\begin{equation}\label{eq:vmin}
  \speed(\altitude) = \max\left(\alpha\altitude,\; \speed_{\min}\right).
\end{equation}
With $\speed_{\min} = 1$~kn, this minimum-speed zone extends up to the threshold altitude $\altitude_{\mathrm{th}} = \speed_{\min}/\alpha = 10$~ft, and a UAV crosses it in a fixed time $t_{\mathrm{th}} = \altitude_{\mathrm{th}}/(\speed_{\min}\sin\fpa_{\max}) = 11.9$~s, both at take-off and at landing. This zone is a technicality of take-off and landing. In the remainder of this section, we only discuss the operations above the minimum-speed zone, and include the time to cross it as the constant $2t_{\mathrm{th}}$ in the trip time.

\subsection{UAV dynamics}
\begin{figure}
\includegraphics{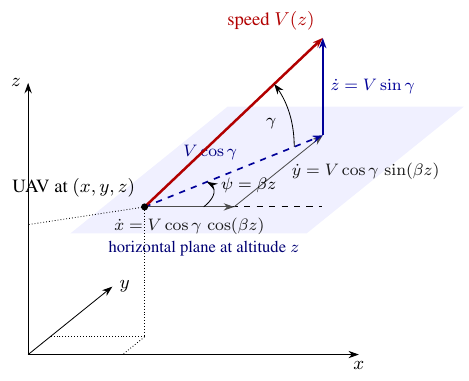}
\caption{Illustration of the speed variables}\label{fig_speedvariables}
\end{figure}
The state of the UAV is its position $(x, y, \altitude)$. The UAV controls only its flight-path angle $\fpa(t)$, i.e., the angle at which the UAV rises relative to the horizontal -- see also \fig \ref{fig_speedvariables}.  Speed and heading follow from the rule~\eqref{eq:speed}--\eqref{eq:heading}. The dynamics are
\begin{align}
  \dot x &= \speed(\altitude)\cos\fpa\,\cos(\beta\altitude), \label{eq:xdot}\\
  \dot y &= \speed(\altitude)\cos\fpa\,\sin(\beta\altitude), \label{eq:ydot}\\
  \dot \altitude &= \speed(\altitude)\sin\fpa, \label{eq:zdot}
\end{align}
with the speed $\speed(\altitude)$ of Equation~\eqref{eq:vmin}. The flight-path angle is bounded,
\begin{equation}\label{eq:gammabound}
  |\fpa(t)| \le \fpa_{\max},
\end{equation}
which represents a simplified climb performance limit. These dynamics are deliberately simple: they ignore acceleration limits, turn-rate limits, wind and energy consumption.

\subsection{Optimal control problem}
The problem for an individual UAV is to find the trajectory in $(x,y,\altitude)$ that minimises the travel time from an origin $(x_1,y_1)$ to a destination $(x_2,y_2)$ on the ground. The only variable that a UAV can adapt is the flight-path angle $\fpa$, i.e., the rate at which it climbs or descends. In an equation:
\begin{equation}\label{eq:ocp}
\begin{aligned}
  \min_{T,\;\fpa(\cdot)}\quad & T \\
  \text{s.t.}\quad & \text{Equations~\eqref{eq:vmin}--\eqref{eq:gammabound} for } t\in[0,T],\\
  & (x,y,\altitude)(0) = (x_1,y_1,0),\quad (x,y,\altitude)(T) = (x_2,y_2,0),\\
  & \altitude(t) \geq 0 .
\end{aligned}
\end{equation}
The dynamics do not depend on absolute values of $x$ and $y$, so the problem is invariant under translation: only the displacement $(\Delta x,\Delta y) = (x_2-x_1, y_2-y_1)$ matters. Note that the problem is \emph{not} invariant under rotation, because the heading depends on the absolute altitude. We write $d = \sqrt{\Delta x^2+\Delta y^2}$ for the trip length and $\chi = \operatorname{atan2}(\Delta y, \Delta x)$ for the bearing of the destination.

\subsection{Analytical properties of optimal paths}\label{sec:analytic}
Before solving Problem~\eqref{eq:ocp} numerically, we derive the main properties of the optimal paths analytically. These properties explain the shape of the numerical solutions in Section~\ref{sec:results} and give a closed-form estimate of the trip time against which the numerical results can be verified.

An intuitive strategy for a trip consists of three phases: climb at the maximum flight-path angle, cruise towards the destination in a layer whose heading points to the destination, and descend at the maximum flight-path angle. We analyse the three ingredients of this strategy in turn: the shape of the climb, its duration, and the choice of the cruise altitude. When needed for numerical illustrations, we use the parameter values of Table~\ref{tab:params}. They are chosen to illustrate the concept rather than to represent a specific UAV; Section~\ref{sec:params} discusses their influence.

\begin{table}
  \centering
  \caption{Parameter values}
  \label{tab:params}
  \begin{tabular}{llr}
    \toprule
    Symbol & Description & Value \\
    \midrule
    $\alpha$ & speed gain & 0.1 kn/ft ($0.169$~s$^{-1}$) \\
    $\beta$ & heading gain (twist rate) & $1^\circ$/ft = 0.01745 rad/ft \\
    $\fpa_{\max}$ & maximum flight-path angle & $30^\circ$ \\
    $N$ & number of segments & $\max(50, \lceil 2z_{\mathrm{peak}}/30\rceil+20)$ \\
    \bottomrule
  \end{tabular}
\end{table}

\subsubsection{Shape of the climb}
Since the heading is tied to the altitude, a climbing UAV turns while it climbs: every foot of climb rotates its heading by $\beta$. At a constant flight-path angle, the UAV moves $\cot\fpa$ feet horizontally per foot of climb. A full turn of the heading requires a climb of $2\pi/\beta$, during which the UAV travels a horizontal distance of $2\pi\cot\fpa/\beta$ along a closed circle. The climb is therefore a helix, whose radius follows from this circumference. The speed does not affect the shape of the helix, because it scales the horizontal and the vertical motion equally.

\begin{proposition}[Climbing is a helix of fixed radius]\label{prop:helix}
For a climb or descent at constant flight-path angle $\fpa \neq 0$, the horizontal track, as a function of altitude, is a circle of radius
\begin{equation}\label{eq:radius}
  R_h = \frac{\cot|\fpa|}{\beta},
\end{equation}
independent of the speed law. Each full turn costs $2\pi/\beta$ of altitude and results in zero net horizontal displacement.
\end{proposition}
\begin{proof}
Dividing Equations~\eqref{eq:xdot}--\eqref{eq:ydot} by Equation~\eqref{eq:zdot} eliminates the speed and time, and gives the derivatives of the horizontal positions with respect to the altitude: $dx/d\altitude = (\cos\fpa/\sin\fpa)\cos(\beta\altitude) = \cot\fpa\cos(\beta\altitude)$ and $dy/d\altitude = (\cos\fpa/\sin\fpa)\sin(\beta\altitude) = \cot\fpa\sin(\beta\altitude)$. Integrating from $\altitude_0$ gives $x - x_0 = (\cot\fpa/\beta)\left[\sin\beta\altitude - \sin\beta\altitude_0\right]$ and $y - y_0 = -(\cot\fpa/\beta)\left[\cos\beta\altitude - \cos\beta\altitude_0\right]$. The terms depending on $\altitude$ describe a circle of radius $R_h = |\cot\fpa|/\beta$, which is traversed once per altitude increment $2\pi/\beta$; the terms depending on $\altitude_0$ determine where on the circle the helix starts.
\end{proof}
With $\fpa_{\max} = 30^\circ$ and $\beta = 0.01745$~rad/ft, the helix radius is $R_h = \cot(30^\circ)/0.01745 = 99$~ft. A UAV can thus climb to any altitude within a cylinder of about 200~ft diameter around its origin, and descend within a similar cylinder around its destination.

\subsubsection{Duration of the climb}
Since the speed is proportional to the altitude, so is the climb rate: the higher the UAV, the faster it climbs. The altitude therefore grows exponentially in time, and every doubling of the altitude takes the same time. Consequently, the climb time grows only logarithmically with the target altitude.

\begin{proposition}[Climb time is logarithmic in altitude]\label{prop:climb}
Climbing at $\fpa_{\max}$ from altitude $\altitude_{\mathrm{th}}$ to altitude $\altitude_c$ takes
\begin{equation}\label{eq:tclimb}
  t_{\mathrm{climb}}(\altitude_c) = \frac{1}{\lambda}\ln\frac{\altitude_c}{\altitude_{\mathrm{th}}},
  \qquad \lambda = \alpha\sin\fpa_{\max} .
\end{equation}
\end{proposition}
\begin{proof}
With $\speed = \alpha\altitude$, Equation~\eqref{eq:zdot} reads $\dot\altitude = \lambda\altitude$, so the altitude grows exponentially with time, $\altitude(t) = \altitude_{\mathrm{th}}\,e^{\lambda t}$, and the time to climb from $\altitude_{\mathrm{th}}$ to $\altitude_c$ is $\lambda^{-1}\ln(\altitude_c/\altitude_{\mathrm{th}})$.
\end{proof}
The exponential climb leads to a convex altitude profile as a function of time. The descending profile is exactly the reverse, with a quick descent at higher altitudes, slowing down gradually as the UAV approaches the ground.

\subsubsection{Choice of the cruise altitude and resulting trip distance}\label{sec_analyticaldistance}
By Proposition~\ref{prop:helix}, the climb and the descent each displace the UAV horizontally by at most $2R_h$, which is small compared with the length of long trips. A long cruise thus covers approximately the whole trip length $d$, at speed $\alpha\altitude_c$. Adding the climb and descent times of Proposition~\ref{prop:climb} and the constant $2t_{\mathrm{th}}$ gives the trip time
\begin{equation}\label{eq:T}
  T(\altitude_c) \approx 2t_{\mathrm{th}} + \frac{2}{\lambda}\ln\frac{\altitude_c}{\altitude_{\mathrm{th}}} + \frac{d}{\alpha\altitude_c}.
\end{equation}
Flying higher costs climb and descent time, which grows logarithmically with the cruise altitude, and saves cruise time, which decreases inversely with the cruise altitude. The UAV should therefore climb higher as long as a relative increase of the altitude saves more cruise time than it costs in climb and descent time.

\begin{proposition}[Optimal cruise altitude]\label{prop:zopt}
Ignoring the heading constraint, Equation~\eqref{eq:T} is minimised at
\begin{equation}\label{eq:zopt}
  \altitude^* = \frac{d\,\sin\fpa_{\max}}{2},
\end{equation}
which is independent of $\alpha$ and $\beta$. At this altitude, the cruise takes $2/\lambda$, independent of the trip length. Taking the heading constraint into account, the UAV cruises at the altitude in $\mathcal{Z}(\chi)$, Equation~\eqref{eq:layers}, that minimises Equation~\eqref{eq:T}. Near $\altitude^*$, the loss due to the discrete layers is at most approximately
\begin{equation}\label{eq:loss}
  \delta T \approx \frac{1}{\lambda}\left(\frac{\pi}{\beta\altitude^*}\right)^2 .
\end{equation}
\end{proposition}
\begin{proof}
$T'(\altitude_c) = 2/(\lambda\altitude_c) - d/(\alpha\altitude_c^2)$ vanishes at $\altitude_c = \lambda d/(2\alpha) = d\sin\fpa_{\max}/2$, where the cruise time is $d/(\alpha\altitude^*) = 2/\lambda$. $T$ is convex there, with $T''(\altitude^*) = 2/(\lambda\altitude^{*2})$. The nearest layer with the right heading is at most $\pi/\beta$ (half the layer spacing $2\pi/\beta$) away, so $\delta T \le \tfrac12 T''(\altitude^*)(\pi/\beta)^2$, which gives Equation~\eqref{eq:loss}.
\end{proof}

The optimal cruise altitude is independent of the speed increase parameter $\alpha$, because the speed gain speeds up the climb and the cruise equally; it is independent of $\beta$, because the twist rate only affects the shape of the path, not the climb rate. With $\fpa_{\max} = 30^\circ$, Equation~\eqref{eq:zopt} gives $\altitude^* = d/4$; this is the estimate used to initialise the optimisation. At the optimum, the cruise lasts $2/\lambda \approx 24$~s for every trip length: a longer trip is not flown longer, but higher and faster. Moreover, the UAV then flies as far in its climb and descent as in its cruise: each climb or descent along the helix covers $\altitude^*/\sin\fpa_{\max} = d/2$, so the distance flown is twice the trip length, independent of $\alpha$, $\beta$ and $\fpa_{\max}$.

Proposition~\ref{prop:zopt} further implies: (i)
  Longer trips spiral up more turns.
(ii) The cruise layer for short trips is determined by the discrete bearings in that direction $\chi$: if $\altitude^*$ is below the lowest layer with the right heading, $\chi/\beta$, the UAV still has to climb to that layer. 
(iii) 
For long trips, the layers with the right heading are close together relative to $\altitude^*$, and the loss~\eqref{eq:loss} is small. The trip time is then almost independent of the direction of the trip.

\begin{figure}
  \centering
  \begin{subfigure}{0.48\textwidth}
    \centering
    \includegraphics[width=\textwidth]{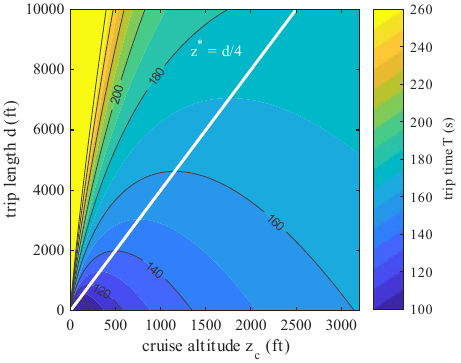}
    \caption{Trip time}\label{fig:Tmap_T}
  \end{subfigure}\hfill
  \begin{subfigure}{0.48\textwidth}
    \centering
    \includegraphics[width=\textwidth]{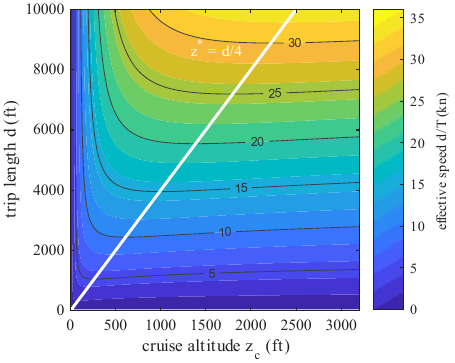}
    \caption{Effective speed}\label{fig:Tmap_v}
  \end{subfigure}
  \caption{ Approximate trip time, Equation~\eqref{eq:T}, and effective speed (direct distance divided by trip time) as a function of the cruise altitude and the trip length, without the heading constraint ($\alpha = 0.1$~kn/ft, $\fpa_{\max} = 30^\circ$). White line: optimal cruise altitude $\altitude^* = d/4$, Equation~\eqref{eq:zopt}.}
  \label{fig:Tmap}
\end{figure}

Figure~\ref{fig:Tmap} summarises Equation~\eqref{eq:T} for trips up to 10000~ft, with the parameters of Table~\ref{tab:params} and without the heading constraint. The trip time (Figure~\ref{fig:Tmap_T}) has a wide, shallow valley along the optimum $\altitude^* = d/4$. Below the optimum, the trip time increases quickly, because the whole trip is cruised at a low speed; above the optimum, it increases only slowly, because the extra climb and descent time grows logarithmically with the altitude. Cruising somewhat higher than $\altitude^*$ is thus closer to the optimum in travel time than cruising somewhat lower. Figure~\ref{fig:Tmap_v} shows the resulting effective speed, i.e., the direct distance divided by the trip time. The effective speed increases with the cruise altitude, since a UAV travels a larger distance at a high speed. Above the optimum, the contours of the effective speed are almost horizontal: once a UAV cruises high enough, increasing altitude hardly decreases its effective speed. This means that the choice between neighbouring layers costs little extra time.

\subsection{Influence of the parameters}\label{sec:params}
We now consider the role of the two design parameters.

\emph{Speed gain per altitude increase, $\alpha$.} For individual flights, all times in Equations~\eqref{eq:tclimb}--\eqref{eq:T} scale with $1/\alpha$, whereas the optimal altitude~\eqref{eq:zopt} and the geometry of the paths~\eqref{eq:radius} do not depend on $\alpha$. A larger $\alpha$ thus makes every trip proportionally faster with the same path. For the collective pattern: the relative speeds between layers, Equation~\eqref{eq:wlin}, scale with $\alpha$, so the absolute conflict rate increases proportionally (the reduction relative to free flight at the same speed does not change, as shown in Proposition~\ref{prop:reduction}). In practice, $\alpha$ is limited by the maximum speed of the UAVs: with a maximum speed $\speed_{\max}$, layers above $\speed_{\max}/\alpha$ cannot be used. The value $\alpha = 0.1$~kn/ft used here implies speeds of 100~kn at 1000~ft. This is a realistic limit for current civil drones, although some civil drones have top speeds above this value. A realistic design would choose $\alpha$ such that the fastest layer is reached at the top of the available airspace, or cap the speed; longer trips would then all cruise in the highest layers.

\emph{Twist rate $\beta$.} The twist rate sets the vertical spacing $2\pi/\beta$ of layers with the same heading, the helix radius $\cot\fpa_{\max}/\beta$, and the safety benefit: the smaller $\beta$, the larger the reduction of the conflict rate (Proposition~\ref{prop:reduction}, Figure~\ref{fig:reductionv2}). 
However, with a smaller $\beta$ the layers for a given heading are further apart, so the choice of cruise speeds is coarser, and short trips may have to climb high before the right heading is available. 

\section{Simulation results}\label{sec:results}

\subsection{Numerical solution}\label{sec:numerics}
To check the analytical results and to visualise the trajectories, we solve the minimum-time Problem~\eqref{eq:ocp} numerically with Pontryagin's minimum principle. This indirect method first derives the conditions that any optimal trajectory must satisfy, and then solves these conditions; it yields a continuous-time solution.

Each state is paired with a costate, $(\lambda_x, \lambda_y, \lambda_z)$, which can be interpreted as the sensitivity of the remaining travel time to a unit displacement in the corresponding direction. The Hamiltonian adds to the running cost (here 1, as every second of flight counts) the rates of change of the states weighted by these costates, $\mathcal{H} = 1 + \lambda_x\dot x + \lambda_y\dot y + \lambda_z\dot z$; with the dynamics~\eqref{eq:xdot}--\eqref{eq:zdot} this becomes
\begin{equation}\label{eq:hamiltonian}
  \mathcal{H} = 1 + \speed(\altitude)\left(A\cos\fpa + \lambda_z\sin\fpa\right), \qquad A = \lambda_x\cos\beta\altitude + \lambda_y\sin\beta\altitude ,
\end{equation}
where $A$ is the projection of the horizontal costate $(\lambda_x, \lambda_y)$ on the heading.
Three properties follow directly from the structure of the problem. First, the dynamics do not depend on $x$ and $y$, so $\lambda_x$ and $\lambda_y$ are constant along the trajectory: the value of horizontal displacement in a given direction does not change during the trip. Second, the optimal flight-path angle minimises $\mathcal{H}$, i.e., it points opposite to the vector $(A, \lambda_z)$, unless this direction is steeper than allowed. In that case, the optimal flight-path angle is set to $\pm\fpa_{\max}$ (positive or negative, depending on the best direction):
\begin{equation}\label{eq:gammaopt}
  \fpa^* = \operatorname{atan2}(-\lambda_z, -A) \quad\text{if } |\operatorname{atan2}(-\lambda_z, -A)| \le \fpa_{\max}, \qquad \text{otherwise } \fpa^* = -\operatorname{sign}(\lambda_z)\,\fpa_{\max} .
\end{equation}
Third, since the final time is free and the problem does not depend explicitly on time, $\mathcal{H} = 0$ along the whole optimal trajectory. The vertical costate follows from
\begin{equation}\label{eq:lambdaz}
  \dot\lambda_z = -\frac{\partial\mathcal{H}}{\partial\altitude}
  = -\speed'(\altitude)\left(A\cos\fpa^* + \lambda_z\sin\fpa^*\right) + \beta\,\speed(\altitude)\cos\fpa^*\left(\lambda_x\sin\beta\altitude - \lambda_y\cos\beta\altitude\right) .
\end{equation}
Together with the dynamics~\eqref{eq:xdot}--\eqref{eq:zdot}, this gives a two-point boundary value problem with four unknowns, $\lambda_x$, $\lambda_y$, $\lambda_z(0)$ and $T$, and four conditions: the three coordinates of the destination and $\mathcal{H}(0) = 0$.

The conditions~\eqref{eq:hamiltonian}--\eqref{eq:lambdaz} have an intuitive interpretation. During the cruise, $\fpa^* = 0$ and $\mathcal{H} = 0$ give $-A = 1/\speed$: the horizontal costate, projected on the heading, equals the inverse cruise speed, i.e., the time it takes to cover one foot. During the climb, the unconstrained optimum~\eqref{eq:gammaopt} is steeper than $\fpa_{\max}$, so the UAV climbs at the maximum flight-path angle, as assumed in Section~\ref{sec:analytic}. Near the cruise altitude, $\lambda_z$ approaches zero, and the flight-path angle decreases continuously from $\fpa_{\max}$ to zero.

Solving the boundary value problem is numerically challenging. Because the heading depends on the altitude, a small change of the initial costate changes the number of helical turns and hence the end point drastically. Moreover, the conditions only characterise candidate optima: every layer the UAV may cruise in gives its own solution. We therefore initialise the method with a coarse discretised solution of Problem~\eqref{eq:ocp}, obtained by direct transcription with trapezoidal collocation \citev{betts1998survey, kelly2017introduction}. This discretised problem is solved from several initial guesses, one for each of the three layers with the correct heading, Equation~\eqref{eq:layers}, closest to the estimate $d/4$ of Section~\ref{sec:analytic} (for trips shorter than 2000~ft, peak altitudes of 100, 300 and 600~ft), and the fastest solution selects the cruise layer. Its states, and the Lagrange multipliers of its discretised dynamics, provide the initial states and costates. The boundary value problem is then solved with MATLAB's collocation solver \texttt{bvp5c}, with the time scaled to $[0,1]$ and $T$ as unknown parameter, with multiple shooting as a fall-back. Each solution is verified by integrating the state and costate equations with \texttt{ode45} (relative tolerance $10^{-10}$), which checks the end-point error and $\mathcal{H} = 0$ along the trajectory.

For all trips reported below, the end-point error is below $10^{-4}$~ft and $|\mathcal{H}| < 10^{-9}$ along the trajectory. Table~\ref{tab:results} summarises the trips in the $x$-direction, and compares the cruise layer and the number of helical turns with those predicted by the analysis of Section~\ref{sec:analytic}.

\begin{table}
  \centering
  \caption{Optimised trips in the $x$-direction (Pontryagin's minimum principle), compared with the cruise layer that minimises the approximate trip time~\eqref{eq:T}.}
  \label{tab:results}
  \begin{tabular}{rrrrrrrrr}
    \toprule
    & & & & \multicolumn{3}{c}{Numerical solution} & \multicolumn{2}{c}{Analytical prediction} \\
    \cmidrule(lr){5-7}\cmidrule(lr){8-9}
    $\Delta x$ & $\Delta y$ & $d$ & $\altitude^*$ & cruise altitude & turns & trip time & best layer & turns \\
    (ft) & (ft) & (ft) & (ft) & (ft) & & (s) & (ft) & \\
    \midrule
    500   & 50 & 502   & 126  & 369  & 1 & {117} & 366  & 1 \\
    5000  & 50 & 5000  & 1250 & 1441 & 4 & {162} & 1081 or 1441 & 3 or 4 \\
    \bottomrule
  \end{tabular}
\end{table}

\subsection{Internal consistency: climbing is spiralling and accelerating}

\begin{figure}
  \centering
  \begin{subfigure}{0.48\textwidth}
    \centering
    \pmpgraphics{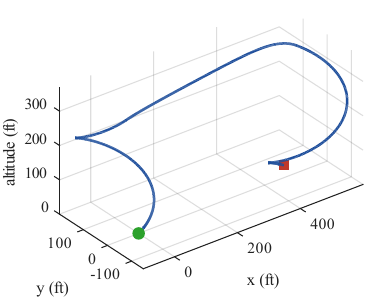}{interim_3d_500-50_v14}
    \caption{Flight path; the apparent sharp corners are an effect of the perspective; see (b) and (c)}\label{fig:short_3d}
  \end{subfigure}\hfill
  \begin{subfigure}{0.48\textwidth}
    \centering
    \pmpgraphics{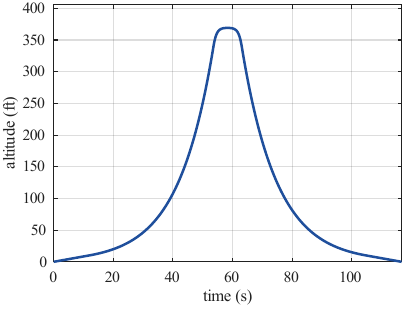}{interim_alt_500-50_v14}
    \caption{Altitude}\label{fig:short_alt}
  \end{subfigure}

  \vspace{2mm}
  \begin{subfigure}{0.48\textwidth}
    \centering
    \includegraphics[width=\textwidth]{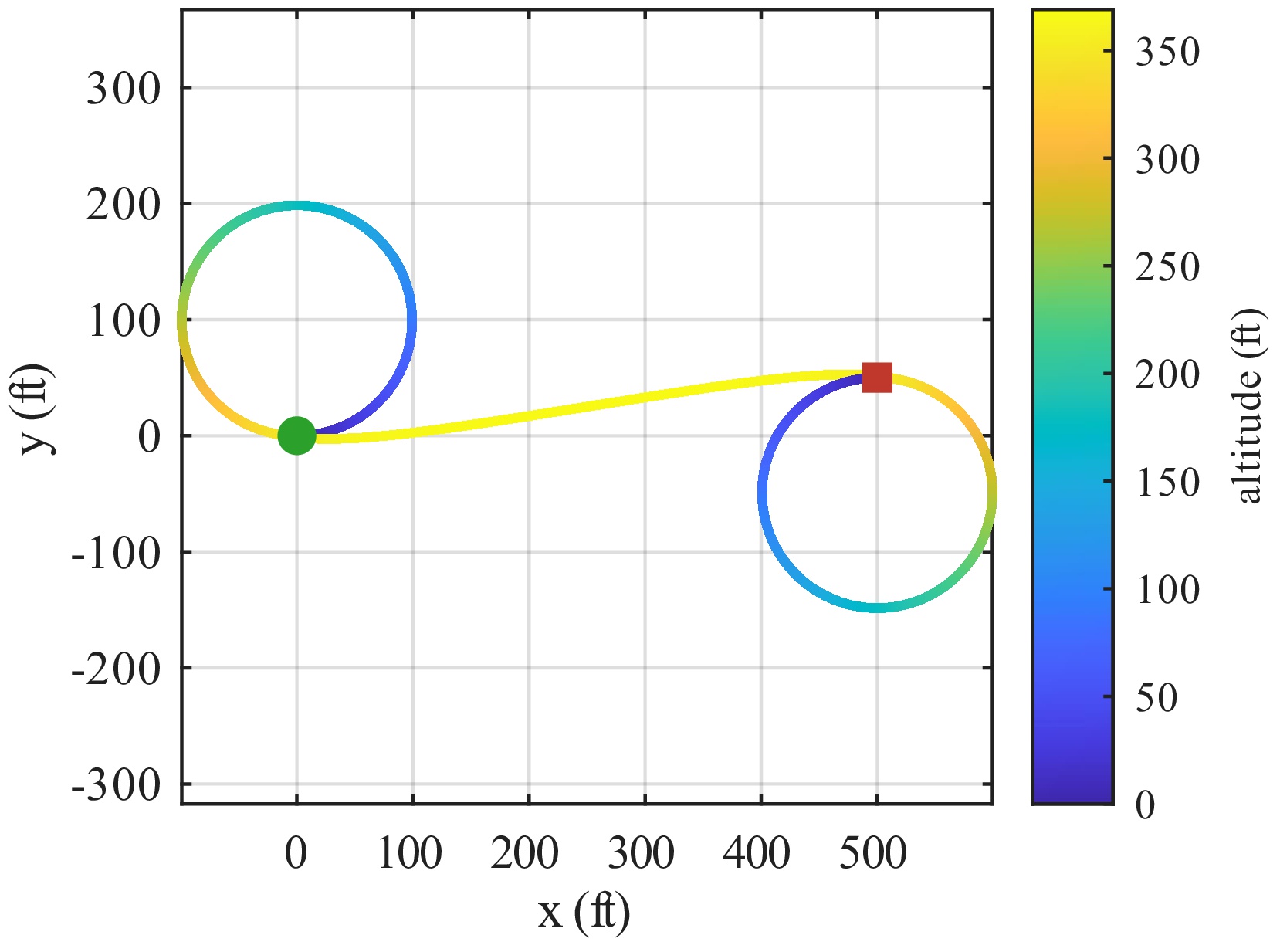}
    \caption{Top view, coloured by altitude}\label{fig:short_top}
  \end{subfigure}
  \caption{Optimal trip to $(\Delta x,\Delta y) = (500, 50)$~ft. Circle: origin; square: destination.}
  \label{fig:short}
\end{figure}

Figure~\ref{fig:short} shows the shortest trip. The UAV takes off in the $x$-direction, which is the only heading available at ground level, and climbs while turning: by the rule, every foot of climb rotates the heading by one degree. Because the destination is only 500~ft away, the continuous optimum $\altitude^* = 126$~ft lies below the lowest layer with the right heading. The UAV therefore climbs one full turn, and chooses its heading close to the bearing of the destination, as predicted. In time it barely cruises, yet it covers most of the distance, before it descends in a second turn to land at the destination. The altitude profile (Figure~\ref{fig:short_alt}) shows the exponential climb predicted by Proposition~\ref{prop:climb}: slow near the ground, where the UAV flies at low speed, and increasingly fast at higher altitudes. The UAV flies faster as it climbs, as required by the rule. The flight-path angle follows the structure predicted by the minimum principle: a climb at the maximum flight-path angle, a continuous transition to a short level cruise, and a descent at the maximum flight-path angle. The UAV cruises at 369~ft, slightly above the layer with the exact bearing of the destination (366~ft): it overshoots slightly to cruise slightly faster, and corrects the small heading error in the descending spiral. This is visible in the top view of the path (Figure~\ref{fig:short_top}).

\subsection{Effect of trip length}

\begin{figure}
  \centering
  \begin{subfigure}{0.48\textwidth}
    \centering
    \pmpgraphics{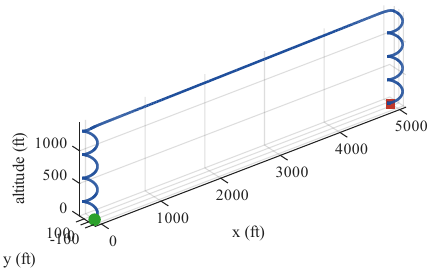}{interim_3d_5000-50_v14}
    \caption{Flight path}
  \end{subfigure}\hfill
  \begin{subfigure}{0.48\textwidth}
    \centering
    \pmpgraphics{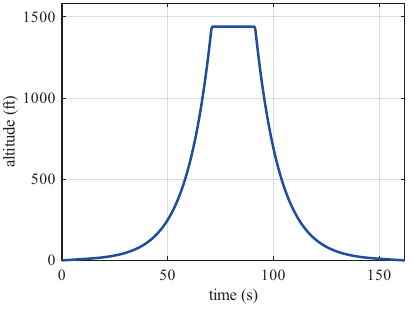}{interim_alt_5000-50_v14}
    \caption{Altitude}
  \end{subfigure}
  \caption{Optimal trip to $(\Delta x,\Delta y) = (5000, 50)$~ft.}
  \label{fig:medium}
\end{figure}

Figure~\ref{fig:medium} shows the trip of 5000~ft in the $x$-direction. It has three phases: a helical climb at the origin, a straight cruise towards the destination, and a helical descent at the destination. The climb follows a helix with a diameter of about 200~ft, consistent with Proposition~\ref{prop:helix}. The spirals are found at the origin and the destination only; the UAV does not change altitude during the cruise. This is in line with the concept: changes of altitude, where interactions may occur, are concentrated near the origin and the destination.

Longer trips spiral up more turns. The trips of 500 and 1500~ft climb one full turn (Tables~\ref{tab:results} and~\ref{tab:bearing}), whereas the 5000~ft trip climbs four full turns to the layer at 1441~ft, where it cruises at 144~kn. This choice emerges endogenously from the optimisation; it was not prescribed. It confirms the expectation that longer trips use faster layers, because it is worthwhile to spend more time spiralling up. The cruise layers and the numbers of turns agree with Proposition~\ref{prop:zopt} (Table~\ref{tab:results}).

\begin{figure}
  \centering
  \includegraphics[width=0.6\textwidth]{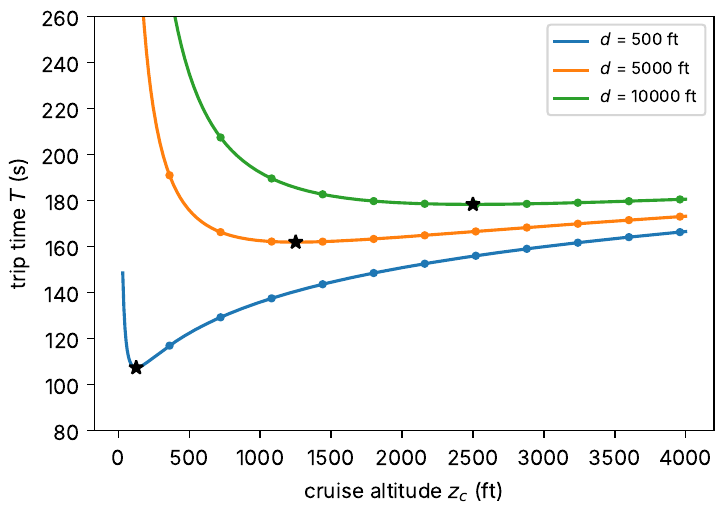}
  \caption{Approximate trip time, Equation~\eqref{eq:T}, as a function of the cruise altitude for three trip lengths. Dots: layers with heading $0^\circ$ (multiples of 360~ft). Stars: continuous optimum $\altitude^* = d/4$.}
  \label{fig:Tz}
\end{figure}

The choice between neighbouring layers is a trade-off between climb time and travel time. Each additional full turn costs extra climb and descent time, and increases the cruise speed by the same amount, $\Delta\speed = 2\pi\alpha/\beta$, which is $360 \cdot 0.1 = 36$~kn with the parameters of Table~\ref{tab:params}. The time gained by flying 36~kn faster decreases with the cruise speed, whereas the extra climb time does not. Near the optimum, both effects almost cancel, so that neighbouring layers are almost equally fast (Figure~\ref{fig:Tz}). For the 5000~ft trip, the analysis predicts that three and four turns are equally fast; the numerical solution chooses four. This flatness of the trip time near its optimum, quantified by Equation~\eqref{eq:loss}, makes the choice between neighbouring layers immaterial for the UAV. It also means that a UAV could select one of several layers, for instance to avoid a busy one, at almost no cost.

The 5000~ft trip is the longest trip for which we present numerical results. Even longer trips spiral up more turns, since the optimal cruise altitude grows linearly with the trip length, Equation~\eqref{eq:zopt}. However, the added benefit of these additional turns becomes less important, and the differences are less than a second.
For longer trips, the optimal number of turns thus has hardly any effect on the travel time.

\subsection{Effect of the direction of the trip}

Since the problem is not invariant under rotation, the direction of the trip matters. For long trips, the direction hardly matters, because the UAV spirals up several full turns anyway, and the layers with the right heading lie close to the optimal cruise altitude.

\begin{figure}
  \begin{subfigure}{0.48\textwidth}
  \includegraphics[width=\textwidth]{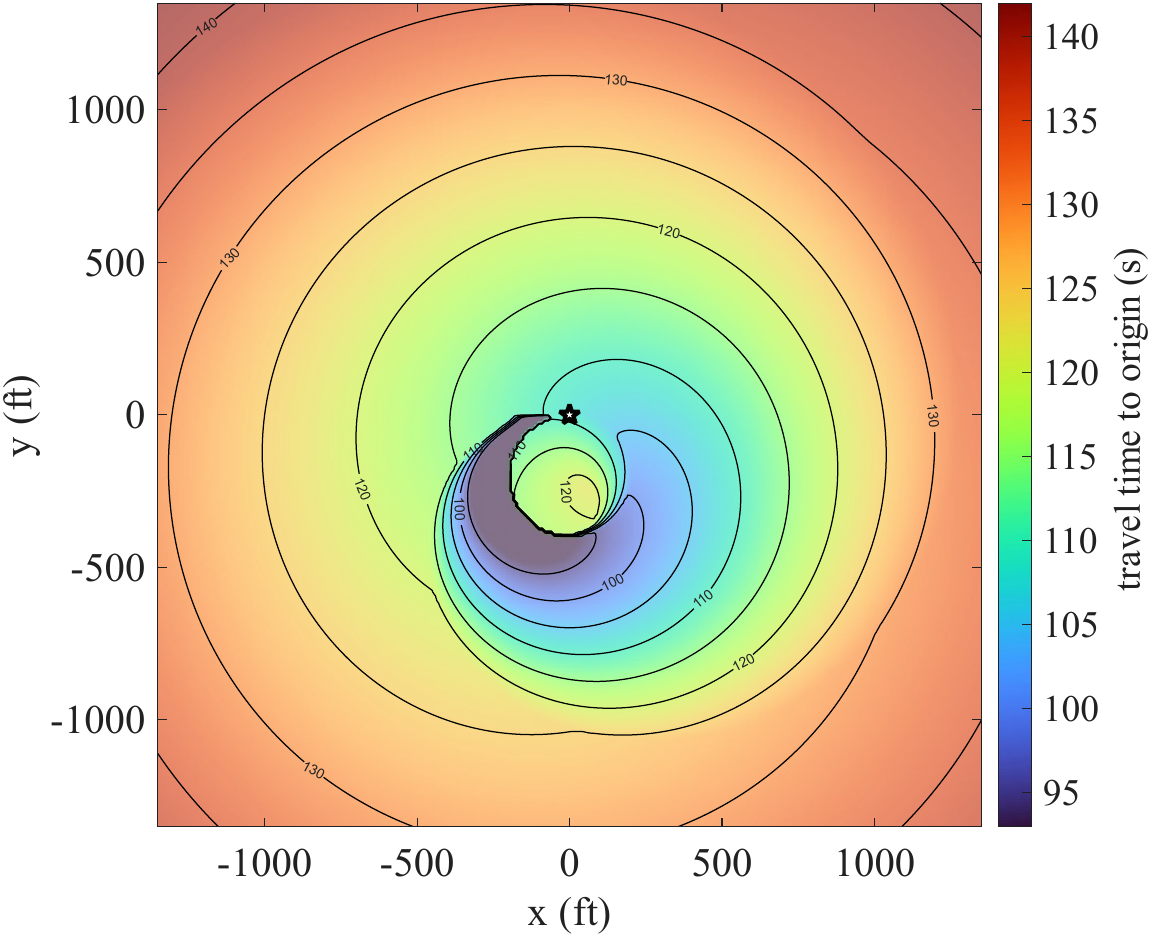}
  \caption{Travel time}\label{fig_traveltimes}
  \end{subfigure}
  \begin{subfigure}{0.48\textwidth}
  \includegraphics[width=\textwidth]{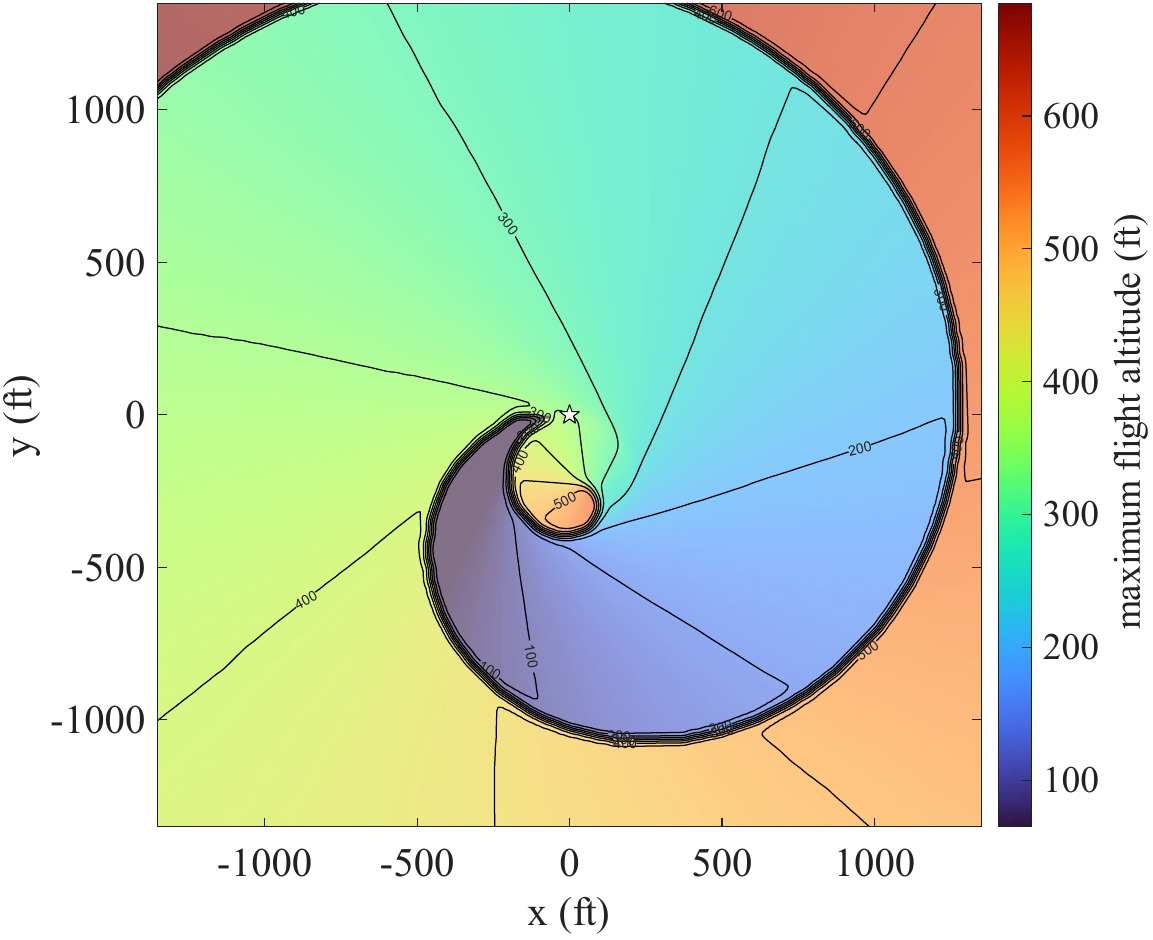}
  \caption{Maximum altitude in the shortest path}
  \label{fig_peakaltitude}
  \end{subfigure}
  \caption{Optimal trips to the destination (0,0,0)}
\end{figure}

To visualise this, we implemented the twisted-layer airspace restrictions into an overall travel-time scheme solved with dynamic programming. The resulting travel times for all locations (x,y,0) towards (0,0,0) are shown in \fig \ref{fig_traveltimes}. (Note that we compute the trips backwards from the destination here and discuss trips towards (0,0,0), instead of from (0,0,0) as in the other figures; this allows us to show the costs for all locations towards the same location in the same graph, and is in line with the interpretation of the Hamiltonian). This indeed shows a discontinuity for some angles, beyond which an additional turn, and hence additional time, is needed. This is even more visible if the maximum altitude of the whole (optimized) trip is visualized, \fig \ref{fig_peakaltitude}. This clearly shows, with thick bands, that for some origins it suddenly becomes more beneficial to take another spiral up. Note that for longer distances, this does not come with a sudden increase in travel time because it is just an additional rotation to get to a shorter travel time. For shorter distances (and before the first full round in the helix is optimal), there is a discontinuity in the travel time. From the reasoning above, it is logical that the travel times are not symmetrically distributed around (x,y)=(0,0).

\begin{figure}
  \centering
  \begin{subfigure}{0.48\textwidth}
    \centering
    \includegraphics[width=\textwidth]{pmp_500-50_top.jpg}
    \caption{$(\Delta x,\Delta y) = (500, 50)$~ft, east}\label{fig:bearing_e}\label{fig:500-50-orientation}
  \end{subfigure}\hfill
  \begin{subfigure}{0.48\textwidth}
    \centering
    \includegraphics[width=\textwidth]{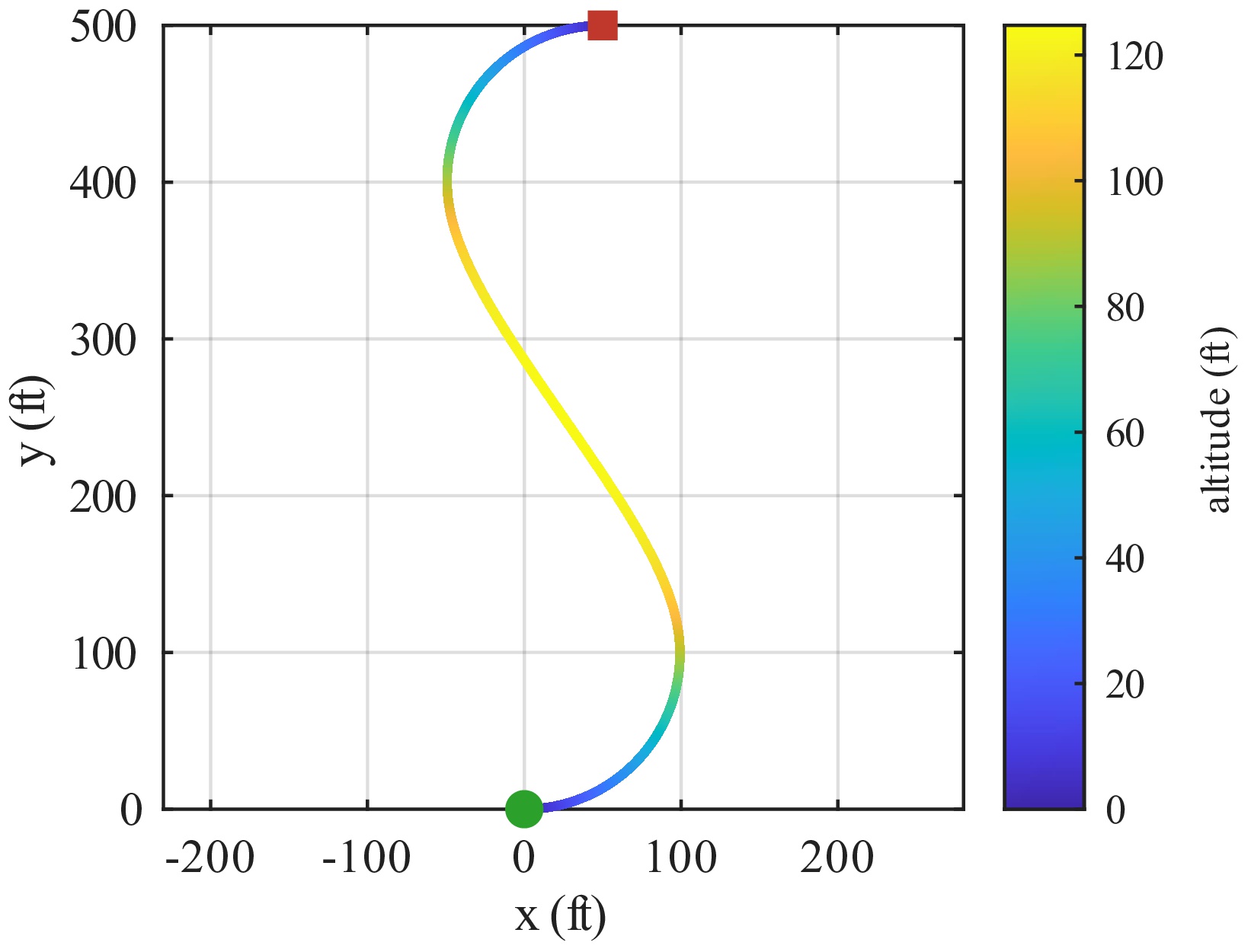}
    \caption{$(\Delta x,\Delta y) = (50, 500)$~ft, north}\label{fig:bearing_n}
  \end{subfigure}

  \vspace{2mm}
  \begin{subfigure}{0.48\textwidth}
    \centering
    \includegraphics[width=\textwidth]{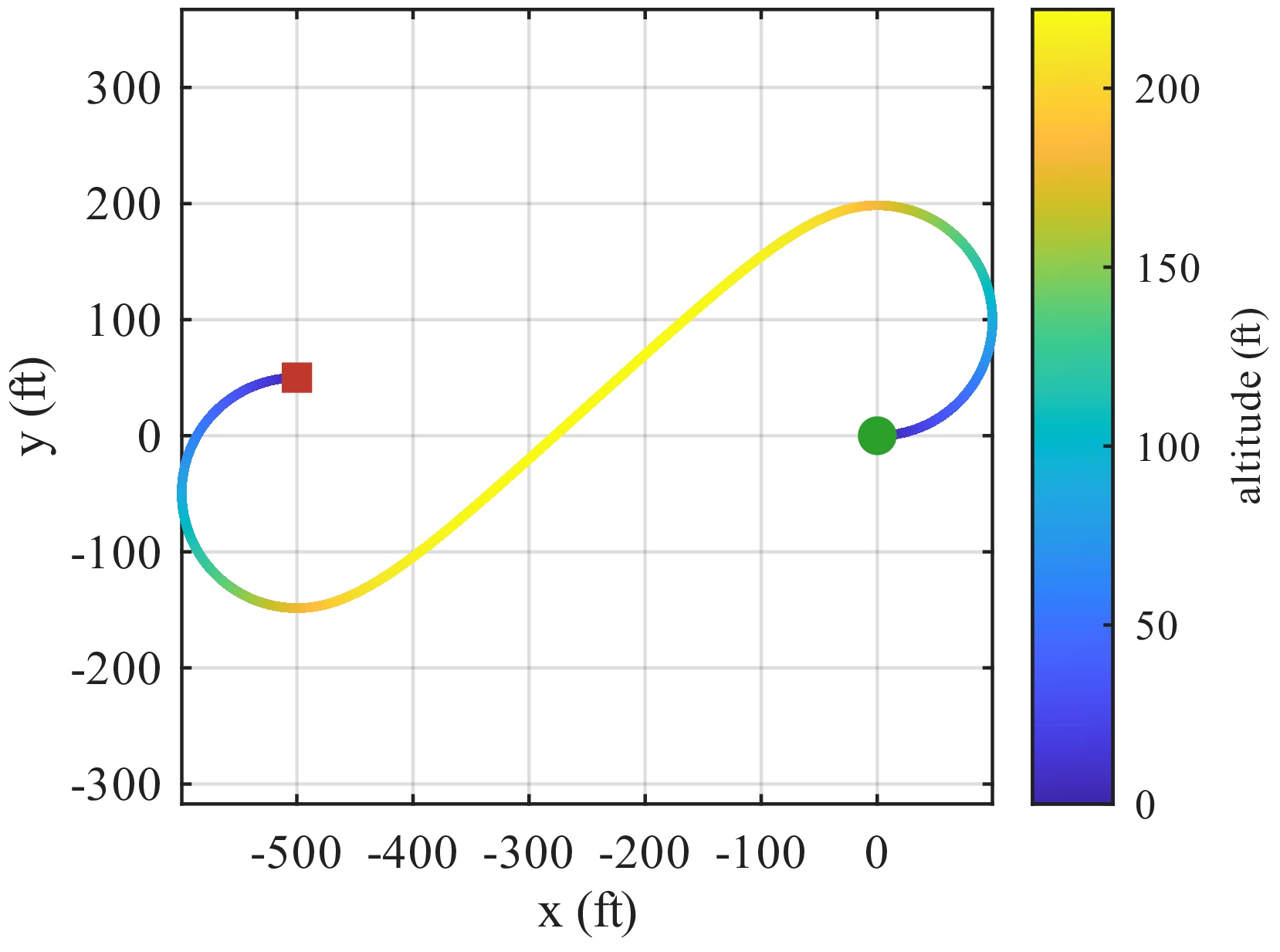}
    \caption{$(\Delta x,\Delta y) = (-500, 50)$~ft, west}\label{fig:bearing_w}
  \end{subfigure}\hfill
  \begin{subfigure}{0.48\textwidth}
    \centering
    \includegraphics[width=\textwidth]{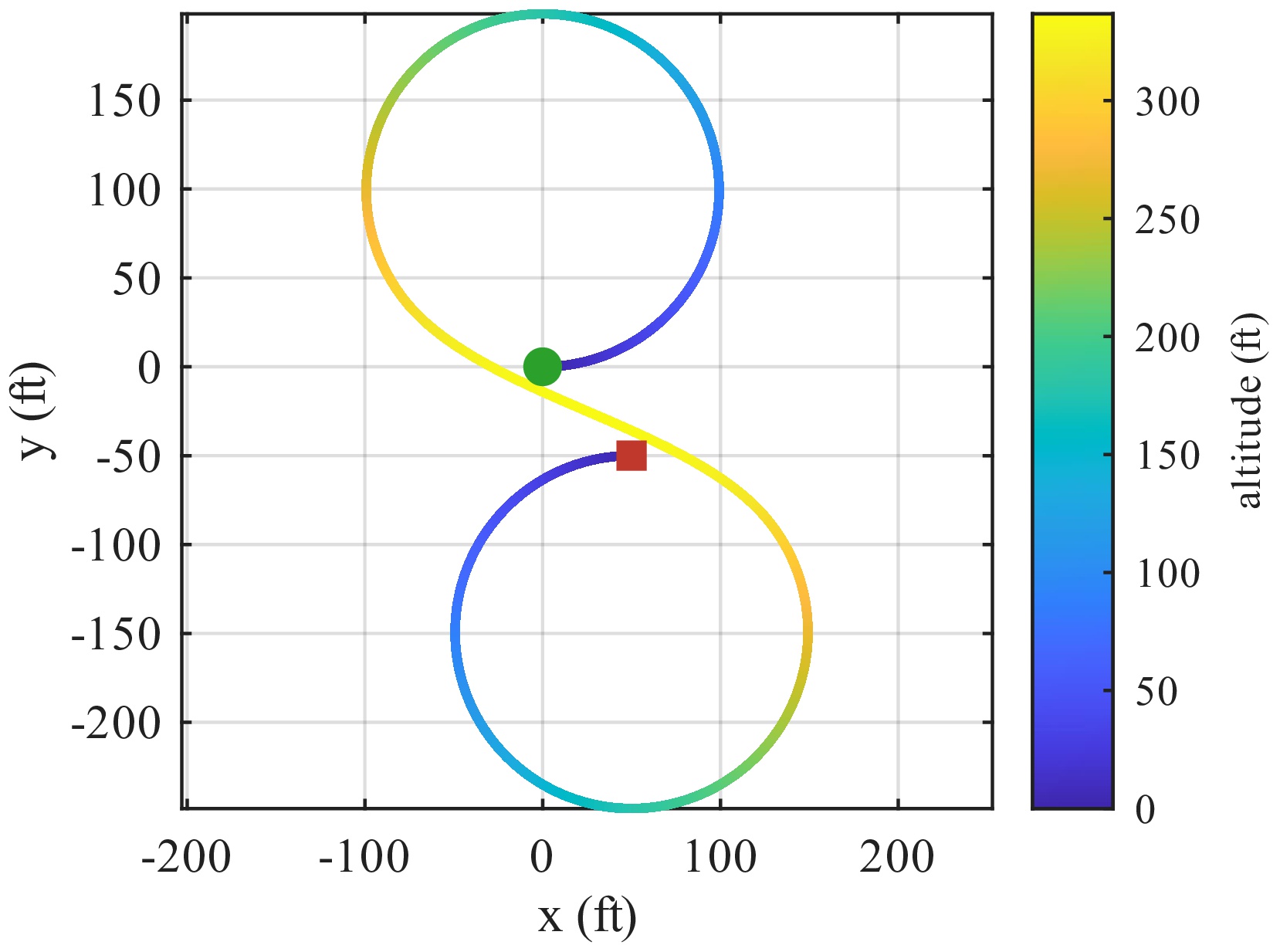}
    \caption{$(\Delta x,\Delta y) = (50, -50)$~ft, south-east}\label{fig:bearing_se}
  \end{subfigure}
  \caption{Top views of optimal trips to destinations in different directions, coloured by altitude. Circle: origin; square: destination. Every UAV takes off heading east ($0^\circ$) and turns left while climbing.}
  \label{fig:bearing}
\end{figure}

So, especially for short trips, the direction does matter. To illustrate, we visualise and analyse these differences for individual trips of about 500~ft in different directions (Table~\ref{tab:bearing} and Figure~\ref{fig:bearing}, all starting from (0,0)). Besides the trip time, Table~\ref{tab:bearing} gives the distance flown along the path, which differs per direction.

We deliberately place no destination exactly due east ($\chi = 0^\circ$). This is the take-off direction: at ground level the heading is $0^\circ$, so only for this bearing could the UAV reach its destination by following the take-off heading close to the ground, without turning. To avoid this special case, the destinations in the $x$-direction are offset by $\Delta y = 50$~ft (in the remainder of the section, we refer again to the distances $\Delta x$ and $\Delta y$ that a UAV should fly, which are visualised from an origin (0,0)). For the same reason, the other destinations are also placed slightly off the cardinal directions (north, east, south and west), e.g., at $(50, 500)$~ft instead of $(0, 500)$~ft. For brevity, we still refer to them by the nearest cardinal direction. 

Every UAV takes off heading east and turns left while climbing. For the destination due east (Figure~\ref{fig:bearing_e}), the UAV climbs a full turn before the heading points towards the destination again, as discussed above. For the destination due north (Figure~\ref{fig:bearing_n}), the climbing helix itself carries the UAV towards the destination: after a quarter turn, the UAV heads north at an altitude of about 90~ft. It continues to climb to 125~ft and descends while still turning, which results in an S-shaped path with hardly any level cruise. This trip takes {94}~s, 23~s less than the same distance to the east. For the destination due west (Figure~\ref{fig:bearing_w}), the UAV climbs half a turn, cruises briefly at 222~ft, and needs 110~s.

We also analyse an extreme case, a very short trip to $(50, -50)$~ft (Figure~\ref{fig:bearing_se}). This trip is only 71~ft long in a straight line, but requires a heading of $315^\circ$, i.e., almost a full turn. The UAV climbs to 337~ft and returns along a figure-eight path. These are extreme examples to showcase the properties of the model: nobody would use a UAV for a 71~ft trip, let alone climb to 340~ft for it. These short trips show that the direction of the destination matters, and matters most for short distances.
The analytical approximation of Section~\ref{sec:analytic} is not suitable for these short trips. It assumes that the cruise covers the whole trip length, whereas the climb and the descent each displace the UAV horizontally by up to $2R_h \approx 200$~ft, which is of the same order as the trip length -- as assumed when the direction is ignored (see section \ref{sec_analyticaldistance}). Instead, for short trips, the displacement during the turns can bring the UAV closer to its destination, as for the trip due north, and the UAV can possibly exploit this translation in the turn.

The fact that, \emph{depending on the general direction}, a flight is either quite direct or involves a considerable detour may influence, for instance, where companies place a distribution center at one particular side of a town. They will want loaded delivery UAVs flying into town to have short trips, while the lighter, empty UAVs can take the longer return trips. This will save energy. 

\begin{table}
  \centering
  \caption{Effect of the direction of the trip (Pontryagin's minimum principle). Distance flown: length of the 3D path. Detour factor: distance flown divided by the straight-line distance $d$.}
  \label{tab:bearing}
  \begin{tabular}{rrrrrrrrr}
    \toprule
    $\Delta x$ & $\Delta y$ & $d$ & $\chi$ & Peak altitude & Turns & Trip time & Distance flown & Detour \\
    (ft) & (ft) & (ft) & (deg) & (ft) & & (s) & (ft) & factor \\
    \midrule
    500    & 50    & 502  & {6}   & 369 & 1.0  & {117} & 1941 & 3.9 \\
    50     & 500   & 502  & {84}  & 125 & 0.35 & {94}  & 713  & 1.4 \\
    $-500$ & 50    & 502  & {174} & 222 & 0.6  & {110} & 1354 & 2.7 \\
    50     & $-50$ & 71   & {315} & 337 & 0.9  & {110} & 1487 & 21.0 \\
    1500   & 50    & 1501 & {2}   & 363 & 1.0  & {133} & 2937 & 2.0 \\
    5000   & 50    & 5000 & {1}   & 1441 & 4.0 & {162} & 10755 & 2.2 \\
    \bottomrule
  \end{tabular}
\end{table}

\section{Discussion and conclusions}\label{sec:conclusions}

This paper proposed the twisted-layer airspace, an airspace rule for UAVs in which both the speed and the heading are prescribed as linear functions of the altitude. 
The proposed concept generalises the layered airspace to a continuum of layers. UAVs at the same altitude have identical velocities and never interact, so interactions can only arise between UAVs at nearby altitudes and when changing altitude.
The main advantage is that the conflict rate between cruising UAVs is significantly reduced, relative to free flight -- depending on the choice of parameters by a factor of 3 to 30, provided that the heading rotates by much less than half a turn over the half-height of vertical separation.
Fewer conflicts translate into fewer resolution manoeuvres, fewer intrusions and a higher capacity.

Optimal single-UAV paths consist of a helical climb, a straight cruise and a helical descent. The helices have a radius determined by the climb angle. Longer trips endogenously spiral up to faster layers, as on a road network.
We numerically optimised trips which yielded the same cruise altitude as the analytical solutions. For longer trips, there are several layers which produce trips of similar duration, so the design provides alternative routes in case of congestion, at very little extra travel time. The airspace is not invariant under rotation, so an outbound trip will yield a different path and travel time than the inbound trip, which mainly shows in short trips. 

From this concept, several aspects can be elaborated further. First, we showed the concept with basic UAV dynamics. Acceleration and turn-rate limits, wind and energy consumption should be included. These can be limiting factors, e.g., when travelling at high speed, or because of turning radii at higher altitudes. Also, even if feasible, a path might no longer be optimal due to, for instance, an undesirably high energy usage. 
Second, the paper considered only single UAVs. The interactions between UAVs will be studied in multi-UAV simulations. Suitable simulation tools exist, for example the BlueSky simulator \citev{hoekstra2016bluesky}. The resulting conflicts could be included as additional costs in the trajectory optimisation, solved in a rolling horizon, so that UAVs choose layers and climb times that avoid busy parts of the airspace. This is a natural extension of, for instance, path planning of pedestrians (in 2D) to a third dimension, with additional constraints. Third, the macroscopic properties of the concept, such as its fundamental diagram \citev{haddad2021traffic, safadi2023mfd}, are a natural next step. The performed safety analysis assumed uniform densities and no conflict resolution. Real demand patterns are not uniform and may concentrate traffic in certain layers. Simulations with multiple UAVs should also shed light on that. These simulations can be done in free airspace, or in constrained urban airspace, which limits the available space due to buildings \citev{aarts2023capacity}. The effect of these conflict-avoiding interactions and space limitations is a topic for further study.

We do not expect the concept to be implemented in legislation in exactly this form. Its value rather lies in opening a new dimension in airspace design: instead of assigning headings to discrete altitude bands, the velocity field of the airspace itself is designed. We hope this contributes to the debate on how to organise future UAV traffic.

\section*{AI statement}
The main ideas presented here and the interpretation thereof are the authors' own. During the preparation of this work, the authors used Claude to help implement the idea in code and to assist with the writing. After using this tool, the authors reviewed and edited the content as needed and take full responsibility for the content of the published article.

\bibliographystyle{plainnat}
\bibliography{references}

\end{document}